# The Structure of Natural Action Predicts Physical Perception

Abdul-Rahim Deeb[1]*, Jason Fischer[2], Leyla Isik[3]

[1] Department of Psychology, Mississippi State University, Starkville, MS, USA

[2] Center for Research in Neuropsychology and Cognitive and Behavioural Intervention, Faculty of Psychology and Educational Sciences, University of Coimbra, Coimbra, Portugal

[3] Department of Cognitive Science, Johns Hopkins University, Baltimore, MD, USA

*Corresponding author: ad2531@msstate.edu

## Abstract

Human perception extends far beyond the particular experiences from which it develops. How the statistical structure of experience supports generalization across distinct physical events remains a fundamental problem in cognitive science. Here we show that the relational structure of everyday experience can quantitatively predict human perception of physical events. We introduce Patchwork, a nonparametric computational framework in which relationships among experienced features support generalization beyond the contexts in which those relationships were acquired. From the statistical geometry of ordinary object manipulation, Patchwork recovers relationships that predict the magnitude of perceptual distortions across distinct classes of physical events, as well as judgments of underlying physical properties. These quantitative predictions are generated without fitting to human behavioral data or specifying the physical laws governing the events. Crucially, the same predictive structure emerges when physical experience is reconstructed directly from natural video. Our findings demonstrate that the relational organization of experience itself supports a degree of abstraction and generalization ordinarily attributed to perceptual mechanisms, suggesting that the organization of perception is grounded in the organization of experience.

A foundational assumption in cognitive science is that sensory systems become tuned to the statistical structure of the natural environment through experience (Attneave, 1954; Barlow, 1961; Simoncelli & Olshausen, 2001; Geisler, 2008). Yet evaluating this hypothesis has remained difficult because it is difficult to measure the relevant environmental statistics independently of the perceptual phenomena they are invoked to explain (Mamassian et al., 2002; Weiss et al., 2002; Stocker & Simoncelli, 2006). Studies measuring natural-image statistics are an important first step (Howe & Purves, 2005; Girshick et al., 2011), but because observers move, look, and manipulate objects, image statistics likely differ substantially from the distribution of first-person experience. A given person’s experience samples only a subset of the world's statistics through active perception and goal-directed behavior (Land & Hayhoe, 2001; Hayhoe & Ballard, 2005; Rothkopf & Ballard, 2009; Straub & Rothkopf, 2021). If experience shapes perception, the relevant statistics are therefore not merely those present in the environment, but those repeatedly encountered as a person looks, moves and acts.

A growing literature on egocentric vision has made the structure of lived experience measurable. Toddlers and adults occupy the same environment, yet receive strikingly different visual input because body size, posture and action determine what enters the first-person view (Smith, Yu, & Pereira, 2011); these distributions change systematically across development (Fausey, Jayaraman & Smith, 2016), predict early object learning (Clerkin et al., 2017), and are actively shaped by the learner’s own behavior (Smith et al., 2018; Bambach et al., 2016, 2018). The same principle extends to adult vision: gaze and movement systematically transform the statistics of visual input, and recent work shows that differences in natural visual experience are mirrored in perceptual sensitivity (Rothkopf & Ballard, 2009; Straub & Rothkopf, 2021; Greene & Balas, 2026). Despite these advances, we still lack a general computational account of how this measured history of experience influences future event perception. The central challenge is therefore to turn natural experience from a descriptive statistic into a predictive model of perceptual organization.

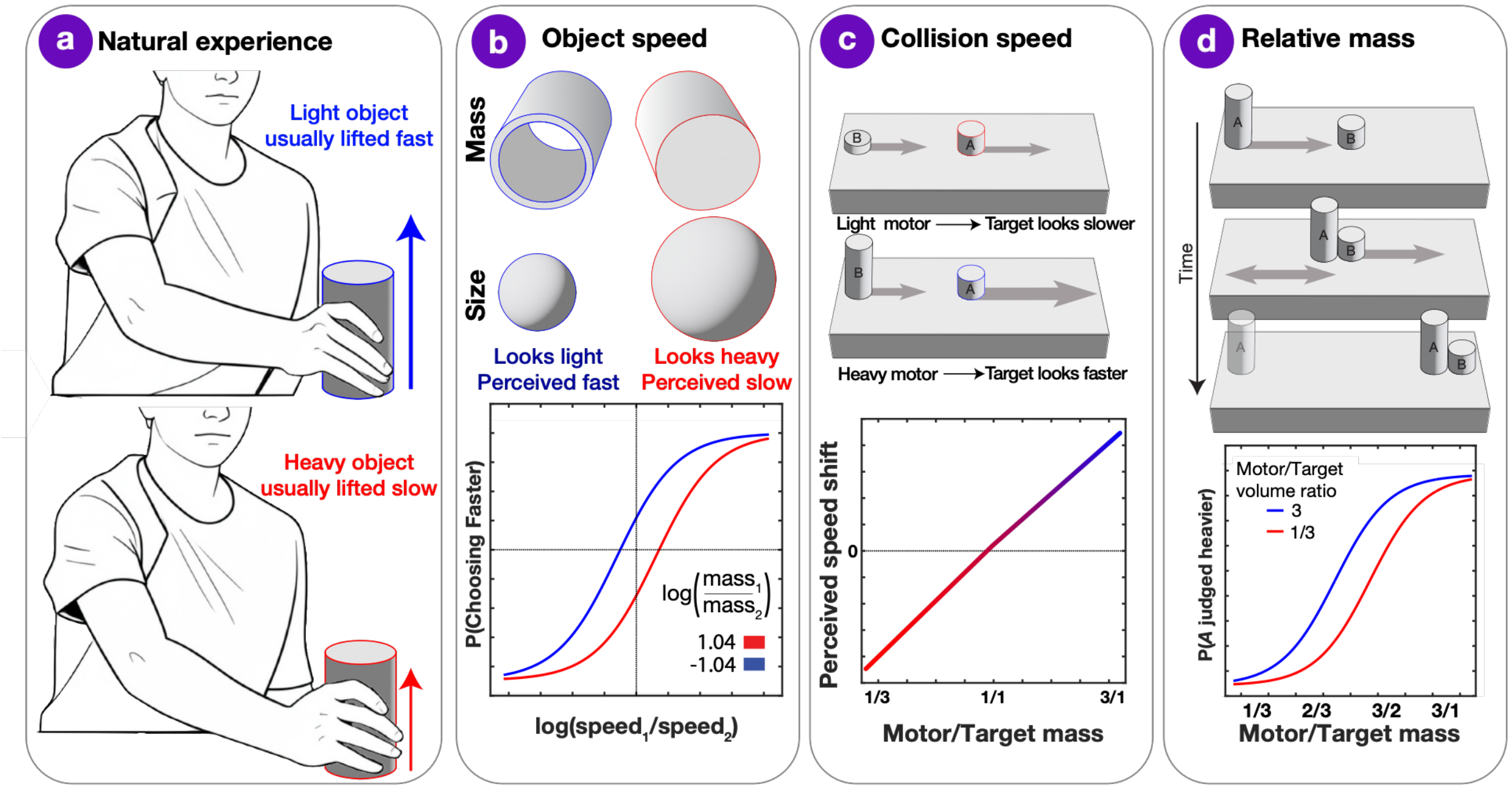

**Fig. 1 Natural experience predicts perception across distinct physical judgments. a.** Everyday object manipulation and observation couples an object’s mass and movement speed: for example, lighter objects tend to be lifted faster, whereas heavier objects tend to be lifted more slowly. Patchwork measures this relationship from natural hand–object interactions and uses its local structure to generate perceptual predictions. **b.** Object-speed perception. Objects that appear heavier, either through differences in mass (top) or size (bottom), are predicted to appear slower at the same physical speed. The predicted psychometric functions shift systematically with relative mass. **c.** Collision-speed perception. The perceived speed of a target object (b) depends on its interaction with a moving motor object (a). A lighter motor produces a slower-appearing target, whereas a heavier motor produces a faster-appearing target. Patchwork predicts a systematic shift in perceived target speed with the motor-to-target mass ratio. **d.** Relative-mass judgments. Observers infer the relative masses of two objects (a and b) from their motions during a collision. Patchwork predicts that judgments vary with the motor-to-target mass ratio and shift with the objects' relative volumes, illustrated for volume ratios of 3/1 and 1/3. Across all three perceptual domains, predictions are derived from the same relationship measured independently in natural experience, without fitting the experiential model to perceptual behavior.

Here we introduce Patchwork, a framework for turning natural experience into perceptual predictions (Deeb, 2025). Building on the principle that experience generalizes according to similarity (Shepard, 1987; Nosofsky, 1986), and on computational approaches that construct predictions from nearby examples (Atkeson et al., 1997), Patchwork asks not only which experiences are relevant, but what relationships among their features should be carried forward. The relationships it uses are measured from natural interaction alone, independently of the behavior they are later used to explain. As experiences accumulate in a feature space, neighboring experiences reveal how those relationships vary locally (Brunsdon, Fotheringham & Charlton, 1996; Shepard, 1968). What is learned is therefore not simply a collection of similar experiences, but a field of local relations among features. Because this structure is preserved rather than collapsed into a single global rule, the geometry of natural experience can be analyzed directly and different perceptual problems can be posed as different queries of the same representation. Experience thus becomes a measured structure that predicts perception, rather than an assumption invoked to explain it.

If perception is shaped by the structure of experience, the strongest evidence for this should be in regularities that persist across developmental and evolutionary time (Shepard, 1984). Physical interaction provides an ideal case: throughout life, observing and acting on objects repeatedly couples their physical properties to the motion required to move and control them. Mass, for example, is especially consequential. In everyday manipulation, object mass systematically shapes movement kinematics, with heavier objects lifted more slowly (Fig. 1a; Weir et al., 1991; Eastough & Edwards, 2007). We therefore measured the statistical structure of hand–object interactions as an important test case across two complementary datasets, using physically grounded measurements to characterize the relationship between mass, volume, and motion (independently of downstream perceptual phenomena). The resulting Patchwork model predicted biases in perceived object speed produced by both mass and size, perceived speed in collisions, and explicit judgments of relative mass (Fig. 1b–d), without fitting the experiential relationships to behavioral data. Crucially, we also showed that these relationships could be recovered directly from egocentric video, by replacing ground-truth object properties with estimates derived from modern computer vision. Together, these analyses test not only whether the statistical structure of physical experience predicts perception, but whether that structure is accessible from the visual experience itself.

## Results

### Patchwork quantifies natural experience

To measure the statistical structure of physical experience, we analyzed 994 hand–object manipulation videos from a natural hand-object interaction dataset (Chao et al., 2021), involving 20 everyday objects manipulated by 10 participants. Each lift was represented by the manipulated object's mass, outer volume, and mean three-dimensional translational speed during active manipulation (Fig. 2a). Our Patchwork model uses the proximity and frequency of these lifting experiences to estimate expected movement speed locally, constructing a continuous mass–volume–speed manifold that is locally smooth rather than imposing a single global relationship (Fig. 2b). For each query, nearby experiences contribute through distance-weighted interpolation, within a neighborhood of nearby interactions. This neighborhood size was established independently of the behavioral predictions (see Methods details).

We characterized the manifold by measuring how expected movement speed changes with object mass and volume. These relationships are expressed as elasticities, $k$, which describe the percentage change in expected speed associated with a change in an object's physical properties. Negative elasticities indicate that increasing a property is associated with slower expected movement. Crucially, this geometry generates different predictions depending on which physical properties vary during a perceptual event. When mass changes while visible size remains fixed, the relevant quantity is the mass–speed partial derivative. When visible size changes for objects of common apparent material, volume and implied mass change together, and the corresponding prediction incorporates both contributions (Fig. 2b, inset). Thus, different perceptual phenomena can be predicted from different relationships within the same experiential manifold. All ecological coefficients were estimated from natural interaction independently of the perceptual judgments examined below.

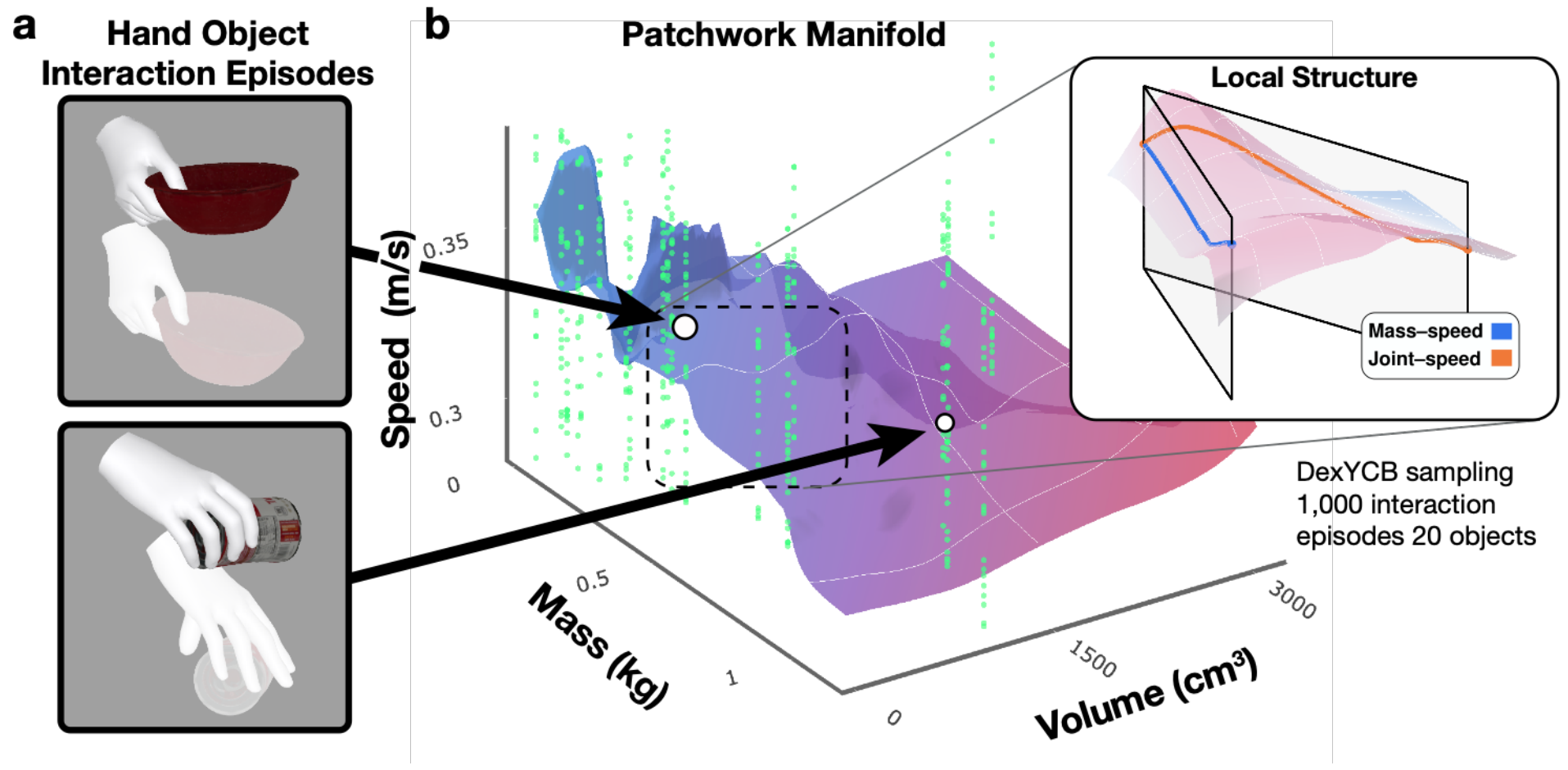

**Fig 2. Measuring the statistical structure of natural physical experience. a.** Examples of hand–object manipulation episodes from DexYCB. **b.** Patchwork representation of 994 manipulation episodes involving 20 everyday objects, represented in a shared mass–volume–speed space. Points represent observed interactions, and the interpolated surface captures the local relationship between object properties and manipulation speed. The inset illustrates two readouts from the same experiential manifold: the mass–speed partial derivative (blue), obtained by varying mass while holding outer volume constant, and the joint mass–volume relationship (orange), obtained by varying volume and implied mass together along a same-material trajectory. These readouts provide distinct predictions for perceptual tasks that manipulate apparent mass or visible size.

Averaging the local gradients across the supported manifold yielded a mass–speed elasticity of $k_m = -0.0356$ (95% actor-block bootstrap CI $[-0.0634, -0.0005]$) and a volume–speed elasticity of $k_v = -0.0524$ (95% CI $[-0.0814, -0.0293]$). When mass and volume increased together, their joint contribution was significantly negative ($k_{\text{joint}} = -0.0880$, 95% CI $[-0.1204, -0.0471]$), consistent with the direction of the perceptual biases illustrated in Fig. 1b. These negative relationships, indicating that larger and heavier objects tended to move more slowly, persisted across tested neighborhood sizes of 25–400 episodes, demonstrating the robustness of the measured structure to the choice of interpolation scale.

## 2. Experience predicts perceived object speed

We first tested whether the ecological relationships recovered from object manipulation predict the mass–speed illusion (Deeb & Fischer, 2026), in which heavier-looking objects are perceived as moving more slowly despite identical physical motion (Fig.1b). In a previously reported speed-discrimination experiment, 101 observers compared the velocities of sequentially presented wooden cylinders that differed in mass but were matched in external dimensions (Fig. 3a, c). The behavioral relationship between apparent mass and perceived speed was characterized by a negative scaling coefficient of $k = -0.0335$ (95% bootstrap CI $[-0.0466, -0.0207]$). Remarkably, Patchwork recovered the same relationship from natural interaction ($k_{\mathrm{m}} = -0.0356$), whereas a global multiple regression fitted to the same ecological observations predicted a weaker effect ($b_m = -0.0217$).

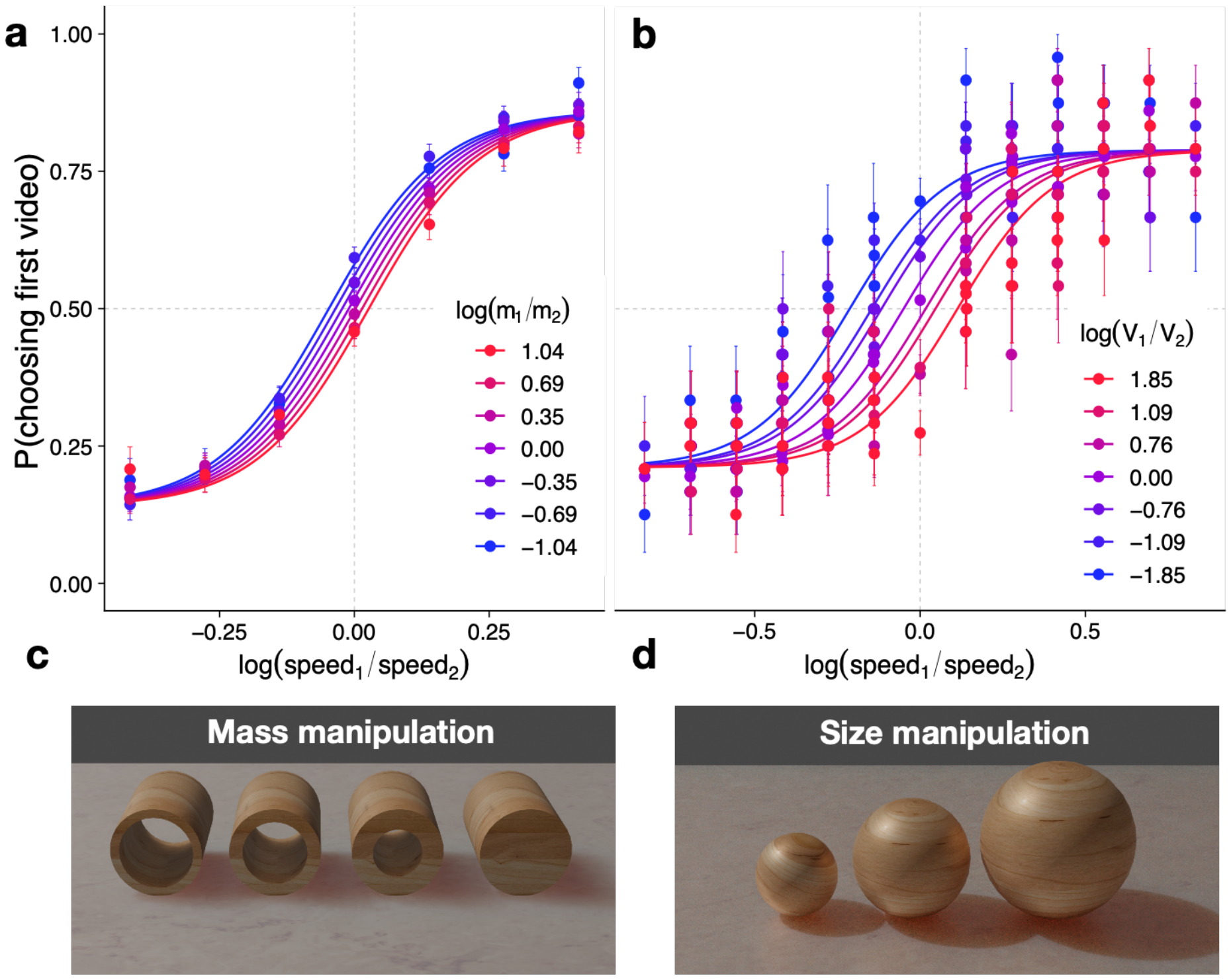

**Fig 3. Patchwork predictions for mass- and size-dependent speed perception.** a. Human judgments in the mass-manipulation task, plotted as the probability of choosing the first video as faster as a function of the log speed ratio between the two videos. Points show condition means ± 1 s.e.m.; curves show Patchwork-predicted psychometric functions for different log mass ratios. b. Human judgments in the size-manipulation task, plotted in the same format. Here, the curves are shifted according to the same-material Patchwork readout, in which differences in visible size imply corresponding differences in both volume and mass. c and d. Example stimulus manipulations. In the mass manipulation, objects differ in mass while visible size is held approximately constant. In the size manipulation, objects differ in visible size, so volume and implied mass covary. Across both tasks, Patchwork predicts that objects associated with greater mass should be expected to move more slowly, thereby shifting perceived speed judgments.

Applying these independently estimated coefficients to the original perceptual judgments, Patchwork reproduced the observed shifts in speed judgments (Fig. 3a), reducing squared prediction error by 11% relative to global regression and 49% relative to speed-only. Participant-level likelihood analyses further confirmed that incorporating the experience-derived mass–speed relationship significantly improved predictions of observers’ choices ($\Delta$log likelihood = 30.21, $t(100) = 3.21$, $p = .0018$).

We next asked whether the same experiential representation could predict the size–speed illusion, in which larger objects appear to move more slowly (Clark et al., 2013; Leibowitz, 1985; Yong & Hsieh, 2017). Unlike the mass manipulation, changes in visible size imply correlated changes in both object volume and mass (Fig. 3b, d). In an independent experiment involving 24 observers, perceived speed decreased systematically with object size, yielding a behavioral scaling coefficient of $k = -0.1087$ (95% bootstrap CI [$-0.1411$, $-0.0742$]). Across the experimental size range, this corresponds to the largest sphere appearing approximately 18% slower than the smallest at the same physical speed.

We therefore used the joint mass–volume relationship recovered from the same Patchwork manifold. This yielded a predicted coefficient of $k_{\text{joint}} = -0.0880$, corresponding to an approximately 15% reduction in perceived speed across the experimental sizes. The prediction was substantially closer to the observed effect than either the global regression ($b_{joint} = -0.0457$) or a Patchwork readout that incorporated mass alone ($k_m = -0.0356$).

Applying these coefficients to the original perceptual judgments, Patchwork reproduced the observed psychometric shifts (Fig. 3b), reducing squared prediction error by 18% relative to global regression and 39% relative to speed-only. Participant-level likelihood comparisons further confirmed that the joint model significantly improved predictions over all three alternatives, including mass-only Patchwork (all $p < .001$).

Together, these experiments demonstrate that two distinct perceptual distortions can be predicted from the same measured experiential structure, without fitting ecological coefficients to either behavioral experiment.

## 3. Experience predicts perceived collision speed

We next asked whether the mass–motion relationship recovered from object manipulation generalizes beyond judgments of single object speed. In a collision experiment, observers matched the perceived post-collision speed of a target object while the apparent volume of the striking motor object varied (Fig. 1c, Fig. 4a, b). Although the target's physical motion was unchanged within each speed condition, larger motor objects made it appear faster, whereas smaller motor objects made it appear slower (Deeb et al., 2026). Across participants, increasing the apparent mass of the motor object increased the perceived speed of the target object (4.38 cm $s^{-1}$ between the smallest and largest motor objects, 95% CI [2.19, 6.57], $t(13) = 4.32$, $p < .001$).

We used the same independently measured mass–speed elasticity to predict the magnitude of this distortion without fitting a collision-specific ecological parameter. Because the colliding objects shared the same apparent material, their relative volumes provided a cue to apparent relative mass. Patchwork matched the behavior bias (4.75 versus 4.38 cm $s^{-1}$) substantially better than a global estimate (2.87 cm $s^{-1}$). Participant-level analysis confirmed that the observed effect was consistent with the independently predicted magnitude ($\beta = 0.91$, 95%

CI [0.45, 1.37], $t(13) = 4.24$, $p < .001$ against zero), whereas global regression required a larger scaling factor ($\beta = 1.51$) to match behavior.

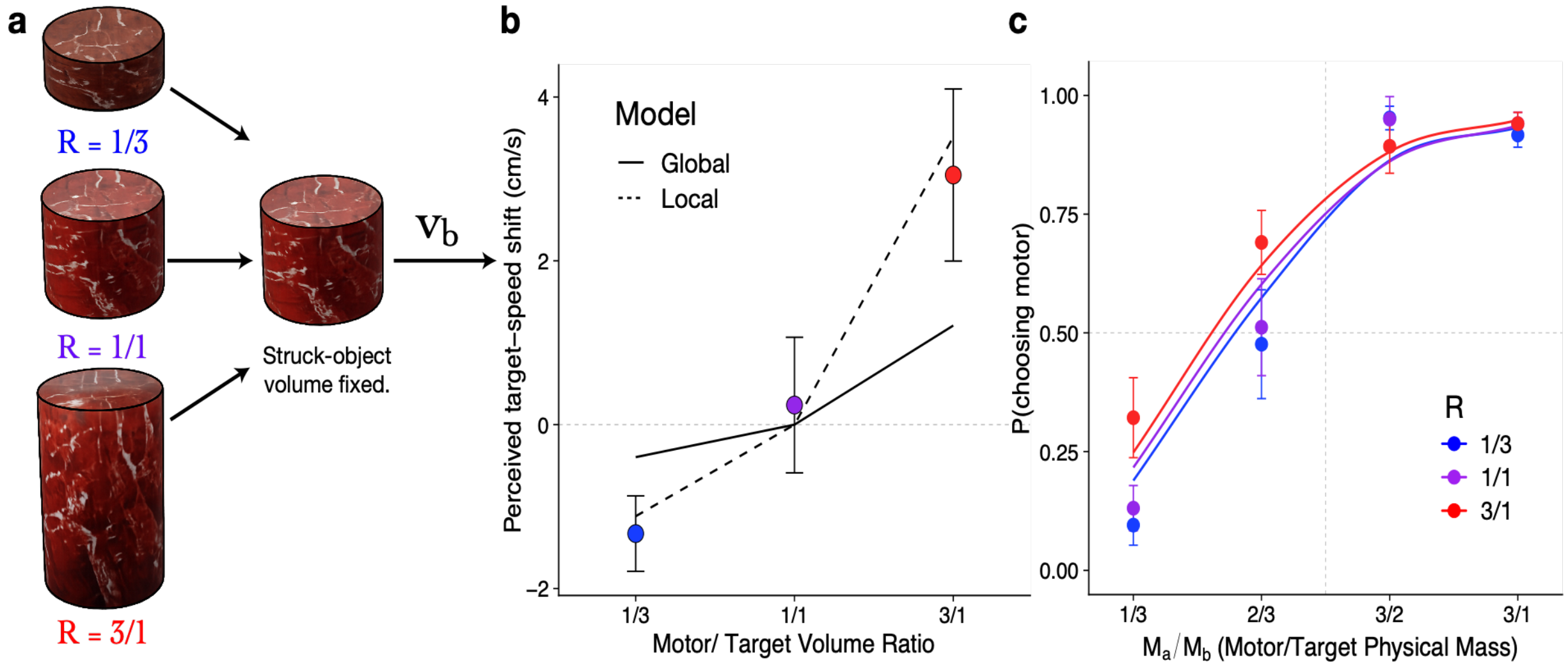

**Fig 4. Patchwork predictions for collision-speed perception and relative-mass judgments. a.** Schematic of the collision manipulation. Varying the apparent mass of the striking object changes the relative mass $R$, while the struck object and its displayed post-collision speed $v_b$ remain fixed. Patchwork predicts the perceived target speed according to $\log \hat{v}_b = \log v_b + k(1 - R)$, where $R = V_a/V_b$ is the motor-to-target apparent-volume ratio and $k$ is the ecological mass–speed coefficient estimated independently from natural experience. **b.** Observed shifts in perceived target speed, averaged across displayed target-speed conditions (points, mean ± between-subject s.e.m.), and predictions from the Patchwork (dashed lines) and global regression models (solid lines). Both predict the direction of the apparent-volume effect, but Patchwork more closely reproduces its magnitude. **c.** Probability of judging the motor object as heavier as a function of the physical motor-to-target mass ratio, shown separately for the three apparent-volume ratios. Points indicate observed judgments and curves indicate Patchwork predictions. The predictions carry forward the transformed target-speed signal from panel b through a fitted logistic decision readout, without re-estimating the ecological mass–speed coefficient.

## 4. Experience transfers to relative mass judgments

Finally, we asked whether this experience-derived transformation of perceived motion could account for explicit judgments of relative object mass (Fig. 1d). In a second collision experiment, observers judged which object was heavier while physical mass ratio and the apparent volume of the motor object varied independently (Fig. 4a, c). Even when physical mass ratio was held constant, increasing apparent motor-object volume increased the probability that it would be judged heavier. Across participants, the difference between the largest and smallest motor objects was 10.1 percentage points (95% CI [2.7, 17.5], $t(6) = 3.34$, $p = .016$).

We used the same independently measured mass–speed elasticity to transform the target object's post-collision velocity and predict relative-mass judgments through a logistic decision readout, without fitting a new ecological coefficient. Because the target object was initially stationary, its post-collision velocity provided a measure of its change in velocity, allowing predictions without reconstructing the motor object's motion or computing the physical mass ratio. Patchwork captured the systematic volume-dependent pattern across all four physical mass ratios (Fig. 4c), although it underestimated the magnitude of the effect ($\beta = 1.80$, 95% CI [0.53, 3.07], $t(6) = 3.46$, $p = .013$).

Together, these experiments extend the experience-derived mass–speed relationship from the perception of isolated objects to the apparent motion of objects following collisions and the inference of relative object mass. Across these different physical judgments, the ecological coefficient remained fixed; the relationship was carried forward into distinct perceptual readouts rather than refitted to each task.

## 5. Recovering the structure of physical experience from vision

The preceding analyses demonstrated that statistical relationships among object properties and movement during physical interaction predict systematic distortions in perception. However, these relationships were characterized using independently measured physical properties and sensorimotor trajectories. Visual observation provides another source of information about the physical world: object weight can be inferred from visible movement (Runeson & Frykholm, 1981), and computational models can recover latent physical properties from video (Wu et al., 2016). We therefore asked whether visual recordings of natural interactions contain sufficient information to reconstruct the same ecological relationships and predict the same perceptual distortions.

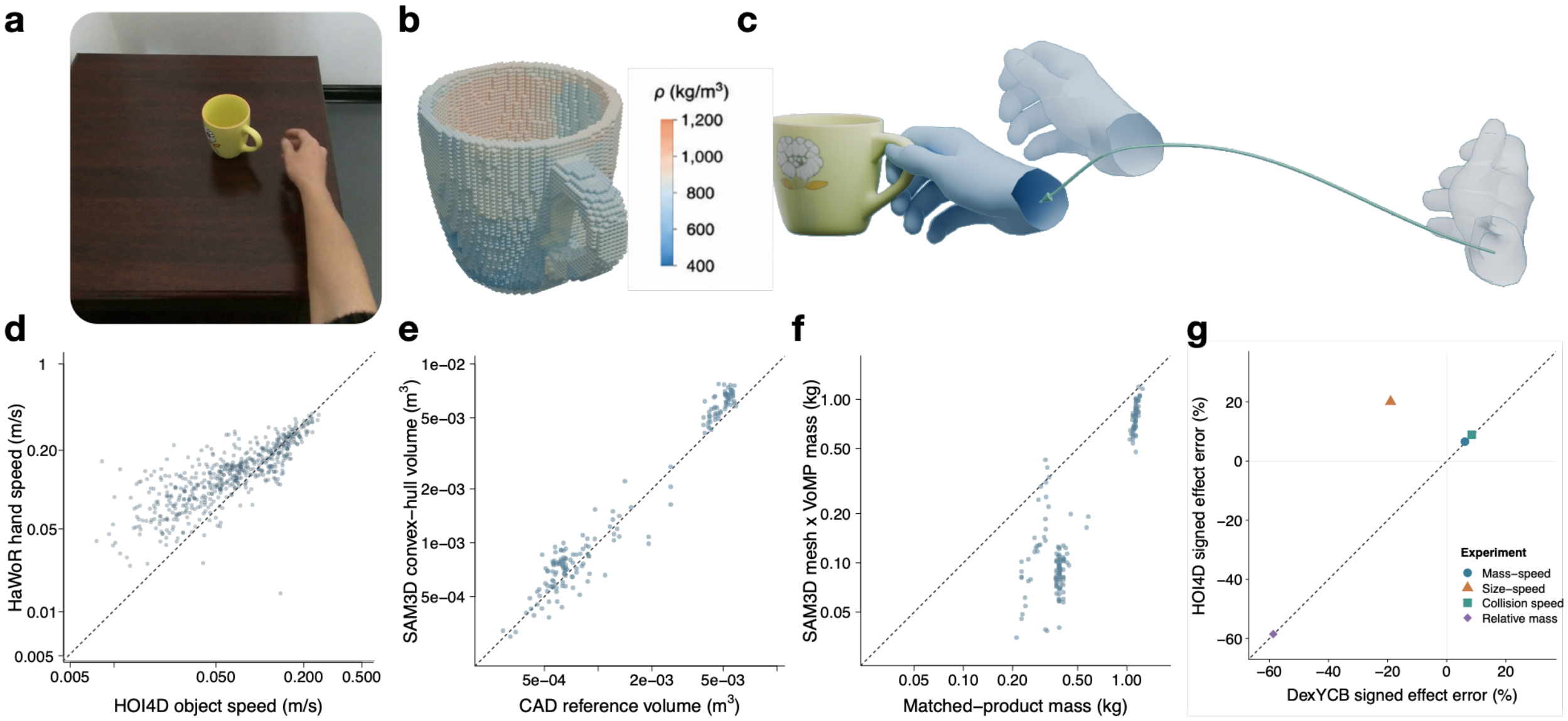

**Fig. 5 | Recovering perceptual geometry from egocentric video.** **a**. Representative RGB frame from HOI4D showing a mug during a hand–object interaction. **b**. Three-dimensional mug reconstruction from SAM3D, with voxelwise material-density estimates from VoMP (colour scale, $kg\ m^{-3}$). Reconstructed geometry and estimated density provide image-derived measures of object volume and mass. **c**. HaWoR reconstruction of articulated hand poses and world-space hand motion during manipulation of the same physical mug. Three selected poses illustrate the carrying movement, with the green curve indicating motion through space. **d**. Correspondence between HaWoR world-space hand speed and HOI4D annotation-derived object speed after correction for camera motion, across 567 carrying cycles. **e**. Reconstructed convex-hull volume compared with reference CAD volume for 180 physical objects. **f**. Image-derived mass, estimated from reconstructed mesh volume and VoMP-predicted density, compared with matched commercial-product reference masses for the same 180 objects. **g.** Signed percentage error in the magnitude of behavioral effects predicted from DexYCB and HOI4D across four experiments. Error was calculated as $100 \times (\text{predicted} - \text{observed})/|\text{observed}|$, allowing comparison across experiments with different response scales. Effects correspond to psychometric PSE slopes for mass–speed and size–speed, the perceived target-speed difference between largest and smallest motor objects for collision-speed judgments, and the corresponding difference in motor-heavier response probability for relative-mass judgments. Relative-mass predictions were evaluated using leave-one-participant-out cross-validation. Positive values indicate overprediction and negative values indicate underprediction of the observed effect magnitude. Dashed diagonal lines in **d–g** indicate equality between the quantities on the two axes; in g, points on the diagonal indicate identical signed prediction errors from DexYCB and HOI4D.

To test this, we analyzed an independent dataset of egocentric hand–object interactions (Liu et al., 2022), using pretrained computer vision models to reconstruct three-dimensional object geometry, estimate material density, and recover hand trajectories while accounting for camera motion (Fig. 5a–c). Starting from human-annotated object masks, the pipeline estimated object volume, mass, and movement speed across 567 carrying interactions involving 180 physical objects. Reconstructed volume and movement speed closely matched reference measurements, while mass estimates were less precise and strongly dependent on object geometry (Fig. 5d–f).

Despite these measurement differences, Patchwork recovered ecological relationships similar to those obtained from direct physical and sensorimotor measurements. The mass–speed elasticity was $k_m = -0.0357$, nearly identical to the original estimate of $-0.0356$. The volume–speed relationship was also negative ($k_v = -0.0948$), yielding a joint coefficient of $k_{joint} = -0.1305$. We then applied these visually reconstructed relationships to the same four behavioral experiments, without fitting ecological coefficients to perceptual judgments (Fig. 5g).

The visually reconstructed relationships closely reproduced the predictions derived from direct measurements for both the mass–speed and collision-speed illusions (Fig. 5g). For size–speed, the visually reconstructed relationship predicted a somewhat stronger effect than observed (kjoint = −0.1305 versus −0.1087), whereas the directly measured relationship predicted a weaker effect (−0.0880). Both approaches also predicted nearly identical volume-dependent biases in relative-mass judgments (approximately 4.2 percentage points), capturing the direction of the effect but underestimating its observed magnitude (10.1 percentage points).

Together, these findings demonstrate that the ecological relationships needed to predict perceptual distortions can also be recovered from visual recordings of everyday physical interactions. Despite differences in measurement procedures and imperfect estimates of object mass, the visually reconstructed relationships generated remarkably similar perceptual predictions, linking the visual structure of natural experience to the organization of perception.

## Discussion

The structure of our experience with the world may reveal a common thread in how we see it and how we reason about it. An object that appears heavier is perceived as moving more slowly, yet when a heavier-looking object strikes another, the struck object appears to move faster. Here we provide a parsimonious account of how these seemingly different perceptual effects are predicted from the structure of ordinary object manipulation, measured independently of the perceptual judgments themselves. From the same representation learned through a dataset of hand-object interactions, Patchwork predicted biases in isolated-object speed, collision-speed perception, and judgments of relative mass. These findings suggest that experience can provide a common source of expectations for distinct perceptual problems, with different judgments drawing on different relationships within the same measured structure.

Generalization is fundamental to inference and prediction because no experience is likely to recur in precisely the form in which it was first encountered (Shepard, 1987). Similarity offers a principle for determining how strongly one experience should influence another, while locally weighted learning provides a means of constructing predictions from nearby observations (Atkeson et al., 1997). Yet these observations also stand in relation to one another. In Patchwork, mass, volume, and movement speed form a continuous field of locally varying relationships, whose geometry specifies how one property changes as others are held constant or allowed to vary. This distinction was consequential for the two speed illusions. Changes in apparent mass at fixed volume recruited the mass–speed relationship, whereas changes in visible size recruited the combined contributions of volume and implied mass. The same experiential representation therefore yielded different quantitative predictions according to which properties varied together. What generalizes from experience may be not simply an expected outcome, but the relationships among features from which different expectations can be constructed.

This flexibility is particularly consequential for intuitive physics, where observers must often infer hidden physical properties from visible motion. Recent accounts have situated intuitive physics within the context of everyday perceptual experience (Vicovaro, 2023) and emphasized the role of approximate visual representations that preserve meaningful aspects of the physical structure of scenes (Bi & Yildirim, 2026). The present findings connect these ideas quantitatively. The mass–speed relationship recovered from natural action predicted how the apparent mass of a striking object altered the perceived speed of its target; that transformed velocity, in turn, provided a compact basis for judging relative mass, consistent with the information available in post-collision optical motion (Todd & Norman, 2026). Earlier work established that perceived mass and velocity can mutually constrain one another during collisions (Deeb et al., 2026). Here, the strength of that coupling was constrained by a relationship measured independently in natural physical experience.

For experience to provide such a common resource, at least some of its relationships must recur across encounters with the world. Yet the experiences available for learning are not randomly sampled from the environment. What we see depends on the actions of those around us, as well as where our bodies go, what our hands encounter, and how our capacities for action develop, producing a structured visual diet through which knowledge of the world is acquired (Smith & Slone, 2017; Smith et al., 2018). We therefore asked whether the relationships identified from annotated object manipulation could be recovered from an independent sample of natural interactions, using computer vision to reconstruct physical properties and movement from egocentric recordings. Despite differences in sampled objects and measurement procedures, the recovered mass–speed elasticity was nearly identical across the two datasets. The recurrence of a perceptually predictive relationship across independently measured samples suggests that its explanatory value reflects regularities of everyday physical experience rather than the particular observations from which it was first estimated.

These findings establish a quantitative relationship between the structure of sampled experience and the organization of perceptual judgments, while leaving open how these relationships are acquired and represented by individual observers. Importantly, the perception of physical events need not depend on first-person experience of the actions involved. Indeed, individuals born without hands exhibit largely typical action perception and retain characteristic neural representations of hands and tools (Vannuscorps & Caramazza, 2016; Striem-Amit et al., 2017). Moreover, many of the physical relationships encountered today have persisted across evolutionary timescales, potentially shaping the organization of perception itself (Shepard, 1984, 1994). The extent to which this organization reflects experience accumulated within an individual's lifetime or evolutionarily established inductive biases therefore remains an open question. Understanding how experiential relationships develop, where they remain stable, and how they are recruited across a broader range of physical events will require measuring more of the world that observers actually encounter. Patchwork and the accompanying computer vision framework provide an exciting opportunity to quantify how, through repeated encounters with the physical world, experience may provide an organized set of relationships from which perception and physical reasoning draw their different answers.

# Methods

## 1. Patchwork representation of experience

The Patchwork Approach (PW) formalizes how the structure of accumulated sensorimotor experience can shape perceptual expectations (Deeb, 2025). Natural experience is nonuniform: observers encounter some combinations of object properties and actions repeatedly and others rarely, in part because experience is structured by the body, goals, and patterns of interaction with the environment (Greene & Balas, 2026; Hayhoe & Ballard, 2005; Smith et al., 2018). PW represents this experiential history as a set of events in a multidimensional space of observable features. An experience $E_i$ is represented as

$$E_i = (f_{i1}, f_{i2}, \ldots, f_{id}),$$

where $f_{ij}$ denotes feature j of event i. Depending on the domain, these features may include size, speed, mass, trajectory, orientation, timing or articulation. They need not be directly specified by a single visual measurement; object mass, for example, can be experienced through manipulation and as examined below, estimated from visual structure.

PW does not assign fixed roles to these dimensions as predictors and outcomes. Instead, the experiential manifold represents their joint organization. Relationships among features can vary across the manifold: two properties that covary strongly in one region of experience may be weakly related or differently related elsewhere. PW assumes that the influence of prior experience is local, an approach computationally related to locally weighted learning, in which expectations are constructed from nearby stored experiences rather than from a single global model (Atkeson et al., 1997). Contributions depend on proximity to the query and the frequency of nearby experiences and are normalized across neighboring observations. Local interpolation therefore supports expectations for novel events without requiring that the precise event have been encountered previously. This extends the longstanding idea that generalization depends on distance and structure in psychological space to a multidimensional history measured from natural sensorimotor experience (Shepard, 1987).

Relationships within the resulting manifold can be characterized by their local geometry. Let F(x) denote a locally interpolated feature field over experiential space. Its gradient is

$$\nabla F(x) = \left(\frac{\partial F}{\partial f_1}, \frac{\partial F}{\partial f_2}, \ldots, \frac{\partial F}{\partial f_d}\right).$$

The partial derivatives describe how the expected feature changes along each dimension while other dimensions are held fixed. In the present application, mass and outer volume locate an interaction in physical-property space, and the locally interpolated field gives expected translational speed. Its mass, volume and joint elasticities provide the ecological coefficients used throughout the behavioral analyses. All are obtained from recorded experience, independently of the judgments they predict.

## 2. DexYCB episodes and physical measurements

The primary ecological dataset was DexYCB (Chao et al., 2021), a multiview RGB-D dataset of hand–object manipulation. We analyzed 1,000 recording episodes involving 10 actors and 20 distinct YCB objects. Each interaction was characterized by the physical mass and outer volume of the manipulated object, together with its mean translational speed. Each experience therefore contributed one observation,

$$E_i = (m_i, V_i, v_i),$$

where $m_i$ denotes object mass (kg), $V_i$ denotes outer geometric volume ($m^3$), and $v_i$ denotes the mean translational speed ($m\ s^{-1}$) observed during interaction $i$. Outer volume was calculated from the convex hull of the object's reference three-dimensional mesh and describes its external spatial extent rather than the amount of material it contains. Because the same physical objects were manipulated repeatedly, mass and volume remained constant across encounters, whereas movement speed varied. Each encounter was retained as a separate observation, preserving the frequency with which particular objects were experienced.

Movement speed was measured from the tracked three-dimensional object-center trajectory, sampled at 30 frames $s^{-1}$. For each recording, we identified the period of active object movement from a smoothed trajectory. Within that period, mean translational speed was calculated from consecutive unsmoothed object positions, excluding invalid tracking transitions. Six recordings with invalid velocity measurements were excluded, leaving 994 manipulation episodes.

## 3. Local interpolation and ecological elasticities

We used the DexYCB interactions to reconstruct how expected movement speed varies with object mass and outer volume. Mass and volume defined each interaction's location in the experiential space, while observed translational speed provided the quantity to be estimated from neighboring experiences. Mass and volume were independently min–max normalized so that differences in their physical units did not determine proximity.

Before estimating the relationships between physical properties and speed, we established the appropriate neighborhood size using ecological prediction accuracy. We evaluated neighborhoods of 25, 50, 75, 100, 150, 200, 300, and 400 episodes using leave-one-object-out validation. For each of the 20 objects, we removed all its recorded interactions, reconstructed the expected-speed field from the remaining objects, and compared the predicted speed at the held-out object's mass–volume coordinates with its observed mean speed. Prediction accuracy, measured by root-mean-squared log-speed error with equal weight given to each object, reached a plateau between 100 and 150 neighboring episodes. We therefore selected an intermediate neighborhood size of 125 episodes, independently of the subsequent mass–speed and volume–speed relationships and their behavioral predictions.

At each location in mass–volume space, expected speed was then estimated from nearby interactions using a tricube kernel. The kernel assigned greater weight to experiences involving objects with similar mass and volume, with contributions decreasing as distance increased. Repeated encounters with the same object contributed in proportion to their frequency. The resulting weighted arithmetic mean of observed speeds defined the interpolated speed field,

$$\mu_{\mathrm{v}}(m, V) = \Sigma_j w_j(m, V)\bar{v}_j,$$

where $\bar{v}_j$ is the mean observed speed for object $j$ and $w_j(m, V)$ is its normalized, frequency-weighted kernel contribution. This field describes the speed expected from the statistical structure of natural experience, rather than the speed perceived by an observer in the behavioral experiments. Importantly, the interpolation procedure was established independently of the elasticities subsequently measured from the field.

We characterized the resulting manifold by examining how expected speed changes locally with object mass and volume. The mass–speed relationship was defined as the logarithmic elasticity of expected speed with respect to mass, holding outer volume constant. Here, elasticity refers to the proportional change in expected movement speed associated with a proportional change in an object's physical properties, rather than to the mechanical property of a material, as such:

$$k_m(m, V) = \partial log\mu_{\mathrm{v}}(m, V)/\partial logm\text{, at fixed } V.$$

Similarly, the volume–speed elasticity described how expected speed changes with outer volume while mass is held constant,

$$k_{\mathrm{v}}(m, V) = \partial log\mu_{\mathrm{v}}(m, V)/\partial logV\text{, at fixed } m.$$

These quantities describe proportional relationships within the experiential manifold. For example, a negative mass–speed elasticity indicates that, at a particular location, greater mass is associated with lower expected speed even when outer volume remains unchanged. Because PW constructs these relationships locally, their magnitude and direction can vary across the manifold. When mass and volume increase together in equal proportion, as for changes in the size of an object with constant density, both relationships contribute to the expected change in speed. The corresponding joint elasticity is therefore

$$k_{joint}(m, V) = k_m(m, V) + k_{\mathrm{v}}(m, V).$$

We evaluated these local elasticities numerically on a $50 \times 50$ grid spanning the observed mass–volume ranges. Local elasticities were estimated using centered finite differences with a multiplicative step of $\delta = 1.02$. At each location, we evaluated the change in log expected speed between $m/\sqrt{\delta}$ and $m\sqrt{\delta}$, holding volume constant, and repeated the procedure for volume while holding mass constant. To avoid extrapolation, we retained only locations where the points used to calculate both derivatives fell within the boundaries of the observed mass–volume distribution. The primary ecological coefficients were calculated by averaging the local elasticities across these supported grid locations. Each supported grid location contributed equally to this average, regardless of how frequently that region was sampled. Encounter frequency influenced the local interpolation, but not the weighting of grid locations in the final

average.Thus, the underlying representation retained locally varying relationships, while the resulting coefficients summarized those relationships for predicting the behavioral effects.

Uncertainty in the ecological coefficients was estimated using 1,000 actor-block bootstrap resamples, preserving the interactions belonging to each sampled actor. Leave-one-actor-out and neighborhood-size sensitivity analyses further assessed the reproducibility of the recovered relationships.

For comparison, we also fitted a global multiple regression relating log movement speed to log mass and log volume across the same 994 episodes. Unlike PW, this model estimated fixed coefficients across the experiential distribution. Its mass coefficient and the sum of its mass and volume coefficients provided corresponding global predictions. A speed-only model provided a baseline with no ecological speed distortion.

## 4. Behavioral speed-discrimination predictions

We tested whether the mass–speed and size–speed relationships recovered from natural object manipulation could predict human speed judgments. Both experiments used a two-interval forced-choice task in which observers viewed two successively presented moving objects and reported which appeared faster. The experiments differed in how object mass and visible size were manipulated.

### *Mass–speed experiment*

We reanalyzed Experiment 1 of Deeb and Fischer (2026), in which 101 observers compared the speeds of wooden cylinders that differed in mass but had identical external dimensions. The cylinders contained different amounts of wood because their internal cavities varied in size. This allowed mass to change while visible object size remained constant. Four material volumes (198.85, 281.21, 397.70 and 562.43 $cm^3$) were crossed with four translation speeds (approximately 27.28, 31.34, 36.00 and 41.35 cm $s^{-1}$). The analysis included 25,856 trials, of which 19,392 compared objects of unequal mass. Full experimental procedures are reported in Deeb and Fischer (2026). Because the cylinders differed in mass while their outer volume remained constant, PW predictions were based on the mass–speed elasticity, $k_m$, recovered from the experiential manifold.

### *Size–speed experiment*

We conducted a new experiment to test whether the same experiential representation could predict speed judgments when object size and implied mass varied together. Twenty-four adults aged 18–55 years, recruited through Prolific, compared the speeds of sequentially presented wooden spheres. Unlike the cylinders, the spheres had no internal cavities: larger spheres contained more material and therefore appeared heavier.

Three sphere radii (2.90, 4.18 and 5.37 cm), corresponding to outer volumes of 102.16, 304.85 and 650.46 $cm^3$, were combined with seven translation speeds (23.7, 27.3, 31.3, 36.0, 41.3, 47.5 and 54.5 cm $s^{-1}$). Object sizes and speeds varied independently across presentation intervals. Videos were separated by a randomly selected interval of 500–1,500ms, and participants responded on desktop or laptop computers in full screen mode. All 24 participants were retained, contributing 10,584 trials, including 7,056 unequal-size trials. Participants provided informed consent, the Johns Hopkins University Institutional Review Board approved the study, and compensation was $10 per hour.

Because changing the size of a solid sphere changes both its outer volume and implied mass, PW predictions used the joint elasticity, $k_{\text{joint}} = k_m + k_V$, derived from the same experiential manifold.

Importantly, both experiments used objects within the physical scale represented in DexYCB (32–3,124 $cm^3$; median 562 $cm^3$): the mass–speed cylinders closely matched the median object volume (562 $cm^3$), while the size–speed spheres spanned 102–650 $cm^3$.

### *Psychometric analysis and model predictions*

We used the same psychometric procedure for both experiments. For each trial, we calculated the ratio of the physical speeds presented in the first and second intervals, $v_1/v_2$, and expressed it on a logarithmic scale, $x = \log(v_1/v_2)$. Responses indicated whether the first or second object appeared faster.

We also defined the volume ratio $R = V_1/V_2$, where the subscripts indicate presentation order. In the mass–speed experiment, $V$ was the volume of wood contained in each cylinder. Since all objects appeared to be made of the same material, $R$ is equivalent to a mass ratio. In the size–speed experiment, $V$ was the outer volume of each solid sphere, which determined its implied mass. Thus, the volume ratio indexed differences in mass in both experiments, although only the size–speed experiment involved changes in visible object size.

Responses were averaged within participants for each combination of physical speed ratio and volume ratio, and then across participants. For each of the seven volume-ratio conditions, we fitted a logistic psychometric function describing the probability that the first object was judged faster:

$$P(y = 1 \mid x) = \lambda + \frac{1 - 2\lambda}{1 + \exp[-s(x - \text{PSE})]}.$$

where (y=1) indicates a first-interval-faster judgment, (s) is the psychometric slope, and $(\lambda)$ is the lapse rate. The point of subjective equality (PSE) is the log physical-speed ratio at which the two objects appear equally fast. Regressing the seven estimated PSEs against $\log R$ provided the observed relationship between object properties and perceived speed.

We then tested whether the ecological coefficients recovered by PW could predict this relationship. Specifically, PW predicts how much faster or slower one object must physically move for two objects of different mass or size to appear equally fast. The predicted PSE was

$$\text{PSE}(R) = \alpha - k \log R.$$

Here, $\alpha$ is the intercept obtained by regressing the seven observed PSEs against $\log R$ and $k$ is the independently estimated coefficient supplied by each model: $k_m$ for PW mass–speed, $k_{\text{joint}}$ for PW size–speed, the corresponding regression coefficient $b_m$ or $b_m + b_V$, or zero for the speed-only control. The psychometric slope and lapse rate were fixed from the equal-volume-ratio condition, and the same intercept was retained across models within each experiment. Thus, models differed only in the predicted effect of object properties on perceived speed. All ecological coefficients were fixed independently of behavioral responses.

Model predictions were compared with observed response proportions using summed squared error and root-mean-squared error across 49 mass–speed cells and 259 size–speed cells, the latter comprising seven volume-ratio levels crossed with 37 distinct numerical log-speed ratios. We additionally evaluated trial-level Bernoulli log likelihood on unequal-mass or unequal-size trials, summing likelihoods within participants and testing paired model differences using two-sided t-tests and 95% confidence intervals. For the new size–speed experiment, uncertainty in the observed behavioral effect was estimated by participant resampling, repeating the psychometric fitting procedure in each bootstrap sample.

## 5. Collision-speed perception

We reanalyzed Experiment 1 of Deeb et al. (2026). Fourteen observers viewed virtual-reality collisions and adjusted a probe object to match the apparent post-collision speed of a struck target. Target appearance remained fixed while the motor object was one-third, equal to or three times the target’s volume. We analyzed the higher incoming motor-speed condition (approximately 0.615 $m\ s^{-1}$), crossed with target post-collision speeds of approximately 0.361 and 0.616 $m\ s^{-1}$, yielding six conditions and 336 valid trials.

Here $R = V_{motor}/V_{target}$. The displayed target speed $v_b$ was adjusted by the same DexYCB mass coefficient used in the isolated mass–speed analysis:

$$log(\hat{v}_b) = log(v_b) + k_m(1 - R), \text{ or } \quad \hat{v}_b = v_b exp[k_m(1 - R)].$$

The contrast $1 - R$ approximates $-\log R$ to first order around equal apparent volumes ($R = 1$), providing a simple ratio-based transfer of the experience-derived mass–speed coupling to collision perception. The global and speed-only comparisons used $b_m$ and zero in the same equation. No collision-specific ecological coefficient was estimated.

Observed shifts were the probe setting minus displayed target speed. Predictions were scored over the six conditions; we also mean-centered observed and predicted shifts within each displayed target-speed level to characterize the apparent-volume pattern by correlation and RMSE. Participant-level contrasts and calibration slopes were calculated from condition means, with uncertainty evaluated across participants.

To assess whether the observed volume-dependent pattern matched the magnitude predicted by PW, we calculated a scaling factor for each participant. After subtracting the mean perceptual shift across the three volume ratios separately at each displayed target speed, we regressed each participant's six residual shifts onto the corresponding fixed model predictions, with the intercept constrained to zero. The resulting slope, $\beta$, quantified the observed effect relative to the predicted pattern: $\beta = 0$ indicated no effect in the predicted direction, whereas $\beta = 1$ indicated agreement with the predicted magnitude. We averaged these slopes across the 14 participants and used two-sided one-sample t-tests against zero and one, together with 95% confidence intervals. This analysis evaluated the calibration of the independently generated predictions; $\beta$ was not used to adjust the ecological coefficients or model predictions.

## 6. Relative-mass judgments from target motion

We reanalyzed Experiment 2 of Deeb et al. (2026), in which seven observers judged whether the motor or target appeared heavier after a collision. Four physical motor-to-target mass ratios (1/3, 2/3, 3/2 and 3) were crossed with the same three apparent motor-to-target volume ratios (1/3, 1 and 3), yielding 12 conditions and 1,059 binary trials. A motor-heavier judgment was coded $y = 1$.

The ecological decision signal depended on the target’s displayed final speed and the apparent-volume ratio:

$$S(k) = log|v_b| + k(1 - R).$$

We inserted the independently estimated PW mass coefficient $k_m$, the global coefficient $b_m$, or zero. Each fixed signal was mapped to responses by a logistic decision readout, $P(y = 1) = logistic(\alpha_d + \gamma_d S)$. The intercept and sensitivity were estimated separately for each signal by binomial generalized linear regression.

Predictive performance was evaluated by leave-one-participant-out cross-validation: for each held-out participant, the logistic readout was fitted to the other six participants and scored on the held-out judgments. Participant-mean Bernoulli log loss and Brier score were the primary predictive metrics, with paired participant tests and bootstrap confidence intervals. Separately, we compared the observed and fitted 12-condition patterns after centering across apparent-volume levels within each physical mass ratio. The figure’s condition curves used full-sample logistic fits; participant-level projection slopes quantified pattern amplitude but were not used to generate the predictions.

We applied the same participant-level scaling analysis used for collision-speed judgments to the relative-mass experiment. Observed and predicted response probabilities were centered across apparent-volume conditions within each physical mass ratio, and each participant's observed pattern was compared with their leave-one-participant-out predictions. Scaling factors were then tested against zero and one across participants, without modifying the fixed ecological coefficients or behavioral predictions.

## 7. Independent image-computable reconstruction in HOI4D

We tested whether the ecological relationships recovered from DexYCB could be independently reconstructed from visual measurements of natural hand–object interactions. We used HOI4D (Liu et al., 2022), an egocentric RGB-D dataset containing annotated object identities, three-dimensional object poses, and hand–object interaction phases. The present analysis focused on four categories of rigid, manipulable objects: mugs, bottles, bowls, and kettles. We combined three pretrained computer vision models to recover object geometry, mass-related information, and movement speed from the recordings: SAM 3D Objects (Chen et al., 2026), VoMP (Dagli et al., 2026), and HaWoR (Zhang et al., 2025), respectively. None of these models was trained on the behavioral judgments or PW predictions.

### *Object geometry and mass reconstruction*

We first reconstructed the manipulated objects' three-dimensional geometry using SAM 3D Objects. For each recording, the target object was identified from HOI4D annotations, and its human-annotated segmentation mask was visually inspected before processing. The corresponding RGB image and object mask were supplied to SAM3D, which reconstructed a three-dimensional surface mesh of the object. All manipulated objects included in the analysis and their corresponding segmentation masks were visually inspected by the experimenter to verify object identity and the suitability of the masks for three-dimensional reconstruction. Available reconstructions were consolidated into object-level estimates, allowing the same physical object to retain consistent geometric properties across repeated interactions.

We extracted two distinct volume measurements from the reconstructed geometry. The first was the volume enclosed by the object's outer convex hull, which describes its overall three-dimensional extent, including any hollow or concave regions. This was the outer-volume coordinate used in PW. The second was the volume enclosed by the reconstructed surface mesh itself, which provided the geometric basis for estimating object mass. Mesh-enclosed volumes were retained only when the selected reconstruction satisfied the recorded mesh-validity criteria.

To estimate mass, we applied VoMP to recover a predicted volumetric density for each reconstructed object. Mean predicted density was combined with the object's valid mesh-enclosed volume to obtain

$$\hat{m} = \bar{\rho}_{\mathrm{VoMP}} \mathrm{V}_{\mathrm{mesh}},$$

where $\bar{\rho}_{\mathrm{VoMP}}$ is the mean predicted density and $\mathrm{V}_{\mathrm{mesh}}$ is the enclosed volume of the SAM3D reconstruction. Thus, PW used the reconstructed outer volume to represent object size and the density-weighted mesh volume to represent mass. Both properties were estimated independently of the behavioral experiments.

### *Validation of reconstructed physical properties*

We evaluated reconstructed outer volumes against reference volumes calculated from the corresponding three-dimensional CAD meshes supplied with HOI4D. Both measurements used outer convex-hull volume, ensuring that the comparison evaluated the same geometric property rather than contrasting external extent with material volume.

To evaluate mass reconstruction, we constructed an external reference database from the UC San Diego Amazon Reviews 2023 product metadata collection. We processed approximately 7.53 million commercial listings across Home & Kitchen, Tools & Home Improvement, Office Products, and Electronics. Searches using product titles and category-specific keywords identified 620,527 initial candidates. Successive rule-based filters excluded accessories, replacement parts, multipacks, and products inconsistent with the intended object identities. Manual inspection of sampled listings informed more restrictive classification criteria, yielding a filtered reference pool of 62,579 candidate products.

For each analyzed HOI4D object, we searched this reference pool for commercially available products of the corresponding category and subtype, using approximate physical dimensions obtained from SAM3D oriented bounding boxes to identify size-compatible matches. Reported product weights provided external reference estimates against which reconstructed mass could be evaluated. Because these products were not necessarily identical to the recorded objects, and commercial listings sometimes report shipping weights or packaging dimensions, the reference values were treated as approximate benchmarks of physical plausibility rather than direct measurements of the objects themselves.

Geometric and mass comparisons were conducted at the physical-object level rather than the interaction level, preventing repeated encounters with the same object from inflating the validation sample. We evaluated correspondence using correlations between log-transformed estimates and references, including within-category comparisons that removed category-level differences. Absolute discrepancies were also summarized using percentage and ratio-based errors.

### *Hand kinematics and carrying episodes*

We next reconstructed movement speed using HaWoR, which estimates three-dimensional hand trajectories while accounting for egocentric camera motion. Because DexYCB movement speeds were measured in physical space, we used HaWoR's world-coordinate hand translations rather than motion relative to the camera.

We extracted observed right-hand positions sampled at 15 Hz and calculated translational speed from consecutive valid three-dimensional positions. Missing or unobserved tracking intervals were not interpolated. For each interaction, we used HOI4D's temporal action annotations to identify the carrying phase between pickup and put-down, rather than estimating movement intervals from a separate velocity threshold. Mean carrying speed was calculated as the arithmetic mean of adjacent-frame speeds within this interval, requiring at least three valid frame pairs.

The resulting dataset contained 567 carrying cycles from 295 recordings involving 180 distinct physical objects across the four categories. Each carrying cycle contributed one movement-speed observation, while repeated interactions with the same object shared its reconstructed mass and volume estimates. These measurements therefore formed a second experiential dataset in which physical object properties were associated with observed movement during manipulation.

To assess the correspondence between hand and object motion, we independently reconstructed object trajectories from HOI4D's annotated three-dimensional object poses. Because these annotations were expressed relative to the moving egocentric camera, we transformed object positions into world coordinates by inverting the frame-specific camera rotation and translation matrices provided by HOI4D. Translational object speeds were then calculated over the same annotated carrying intervals and compared with the world-coordinate hand speeds recovered by HaWoR. Three-frame smoothed carrying speeds were retained for the primary PW analysis, while unsmoothed and five-frame smoothed estimates were evaluated separately to assess sensitivity to the velocity-estimation procedure.

### Reconstruction of Patchwork predictions

We constructed an independent PW manifold from the reconstructed mass, outer volume, and mean carrying speed of each HOI4D interaction. We applied the same frequency-weighted local interpolation and elasticity calculations used for DexYCB, retaining the previously established neighborhood size of $n_{\text{local}} = 125$. Local mass–speed and volume–speed elasticities were evaluated using the same finite-difference procedure and $50 \times 50$ grid, retaining only locations supported by the observed HOI4D mass–volume distribution.

The resulting PW coefficients were calculated by averaging the local elasticities across supported locations, as in the DexYCB analysis. Because the manifold was reconstructed from the HOI4D observations themselves, its geometry and resulting ecological coefficients were determined independently of the DexYCB dataset. Uncertainty was assessed using 1,000 physical-object-block bootstrap samples, preserving all carrying cycles belonging to each sampled object and accounting for changes in supported query locations across resamples.

Finally, we applied the HOI4D-derived ecological coefficients to the same behavioral experiments used to evaluate DexYCB. The reconstructed mass–speed elasticity supplied predictions for mass–speed discrimination, collision-speed judgments, and relative-mass judgments, whereas the joint mass–volume elasticity supplied predictions for size–speed discrimination. The behavioral baseline parameters, stimulus definitions, and statistical comparison procedures were identical to those used in the DexYCB analyses. Thus, the HOI4D reconstruction provided an independent test of whether physical relationships recovered through computer vision could reproduce the perceptual predictions obtained from reference physical-property measurements.

## 8. Statistical reporting and data availability

PW coefficients $k$ and global regression coefficients $b$ are log–log elasticities; the collision models apply these coefficients as fixed gains to the contrast (1-R). Correlations are denoted (r), and physical-property ratios are denoted (R). Ecological movement speeds are reported in $\text{m s}^{-1}$ and collision-speed shifts in $cm\ s^{-1}$. Confidence intervals are 95%, and behavioral model comparisons use participant-level statistics to account for repeated observations. Derived ecological data, behavioral analysis scripts, and computer vision reconstruction settings are available upon request.

## Methods references

## Supplementary Information

### Supplementary Note 1 | Ecological structure and elasticities

The resulting manifold revealed systematic relationships among physical properties and movement speed. Across the 20 objects, mass and outer volume were strongly correlated (log–log Pearson $r = .755$), and both mass ($r = -.643$) and volume ($r = -.623$) were negatively associated with manipulation speed.

### Supplementary Note 2 | Mass–speed and size–speed model comparisons

We applied these independently estimated coefficients to the original perceptual judgments, retaining common psychometric parameters across competing models. Across 49 psychometric conditions, Patchwork reproduced the observed shifts in speed judgments with lower squared prediction error ($SSE = 0.0230$) than either the global regression ($SSE = 0.0258$) or a speed-only model that assumed no mass-dependent distortion ($SSE = 0.0451$). This represented a 49% reduction in squared error relative to speed-only. Trial-level likelihood comparisons across 19,392 unequal-mass trials confirmed that Patchwork predicted observers' choices more accurately than speed-only ($\Delta$log likelihood = 30.21, $t(100) = 3.21$, $p = .0018$). Thus, the mass–speed relationship measured independently from natural object manipulation closely recovered the magnitude of the perceptual illusion without fitting an ecological coefficient to the behavioral data.

Applying these coefficients to 7,056 unequal-size trials, Patchwork closely reproduced the observed shifts in the psychometric functions (Fig. 3b). Across 259 conditions, the joint model produced lower squared prediction error (SSE = 1.504) than the global regression (SSE = 1.833) or speed-only (SSE = 2.480), reducing error by 18% and 39%, respectively. Participant-level likelihood comparisons confirmed that Patchwork outperformed the global model ($\Delta$log likelihood = 37.65, $t(23) = 3.79$, $p < .001$), speed-only ($\Delta$log likelihood = 111.79, $t(23) = 5.11$, $p < .001$), and the mass-only Patchwork readout ($\Delta$log likelihood = 51.15, $t(23) = 4.10$, $p < .001$). Incorporating the additional relationship between volume and movement speed therefore improved predictions beyond the mass–speed relationship alone.

## Supplementary Note 3 | Collision-speed calibration and prediction error

A participant-level analysis of the six experimental conditions confirmed the predicted volume-dependent pattern. The observed pattern had a mean scaling factor of $\beta = 0.91$ relative to the fixed Patchwork prediction (95% CI [0.45, 1.37]), significantly greater than zero ($t(13) = 4.24$, $p < .001$) and consistent with the independently predicted magnitude. Global regression also captured the volume-dependent pattern, although its smaller ecological coefficient required a scaling factor of $\beta = 1.51$ to match the observed responses.

Across the six population conditions, Patchwork reproduced the volume-dependent component of perceived target speed ($r = .939$, RMSE = 0.719 cm $s^{-1}$), compared with RMSEs of 0.943 cm $s^{-1}$ for the global regression and 2.023 cm $s^{-1}$ for speed-only. Participant-bootstrap estimates indicated that Patchwork reduced population-level prediction error relative to speed-only (RMSE improvement = 1.30 cm $s^{-1}$, 95% CI [0.04, 1.94]). Thus, a relationship recovered from everyday object manipulation quantitatively predicted how apparent mass distorts the perceived motion of a different object following collision.

## Supplementary Note 4 | Relative-mass judgments: model comparison

Despite this minimal representation, Patchwork reproduced the systematic separation of the three apparent-volume conditions across all four physical mass ratios (Fig. 4c). A participant-level analysis confirmed that the predicted volume-dependent pattern was reliably expressed in human judgments ($\beta = 1.80$, 95% CI [0.53, 3.07], $t(6) = 3.46$, $p = .013$), although the model underestimated its magnitude. Across the 12 conditions, leave-one-participant-out predictions captured the volume-dependent component of relative-mass judgments ($r = .861$, RMSE = .054), compared with RMSEs of .061 for global regression and .072 for speed-only. Thus, a single experience-derived transformation of the struck object's velocity predicted systematic biases in judgments about the relative masses of two interacting objects, without requiring an explicit simulation of the collision.

## Supplementary Note 5 | HOI4D reconstruction validation and ecological robustness

The pipeline accurately recovered object volume (Fig. 5e) and movement speed (Fig. 5d), while preserving substantial information about mass (Fig. 5f). Across 180 physical objects, reconstructed outer volume closely matched reference CAD geometry (log–log Pearson $r = .982$; within-category $r = .852$; median absolute percentage error = 17.3%). Estimated mass also correlated strongly with matched commercial-product references ($r = .911$; within-category $r = .807$), although absolute accuracy was lower (median absolute percentage error = 65.5%). These estimates were closely associated with reconstructed volume ($r = .986$), reflecting their dependence on geometry as well as predicted density. Three-frame-smoothed, world-coordinate hand speeds closely corresponded to object speeds independently reconstructed from HOI4D annotations ($r = .850$; mean absolute error = 3.98 cm $s^{-1}$; 567 carrying cycles). Thus, the pipeline recovered the geometric and kinematic structure of manipulation with high fidelity, while providing a less precise, geometry-dependent estimate of mass.

Applying Patchwork to these reconstructed interactions recovered the negative ecological relationships observed in DexYCB. The mass–speed elasticity was $k_{\mathrm{m}} = -0.0357$, closely matching the DexYCB estimate of −0.0356. The volume–speed elasticity was $k_{\mathrm{v}} = -0.0948$, yielding a joint coefficient of $k_{joint} = -0.1305$ (95% physical-object bootstrap CI [−0.2113, −0.0058]). These relationships were robust to the velocity estimator: unsmoothed carrying speeds yielded $k_{\mathrm{m}} = -0.0390$ and $k_{joint} = -0.1190$, while five-frame smoothing yielded $k_{\mathrm{m}} = -0.0258$ and $k_{joint} = -0.1213$. The stronger volume component accounted for most of the joint coefficient's magnitude. Despite differences in datasets and measurement procedures, the reconstructed manifold thus preserved the negative ecological relationships needed to generate perceptual predictions.

## Supplementary Note 6 | HOI4D perceptual predictions across four experiments

We applied these coefficients to the same behavioral experiments, keeping the ecological estimates fixed independently of perceptual judgments. For the mass–speed illusion, the reconstructed coefficient ($k_{\mathrm{m}} = -0.0357$) closely matched the observed behavioral relationship (−0.0335) and the DexYCB prediction (−0.0356). Across 49 psychometric conditions, the image-derived model achieved an RMSE of .02169, compared with .02169 for DexYCB Patchwork and .03033 for speed-only. Both datasets slightly overpredicted the observed mass–speed effect, by 6.6% for HOI4D and 6.2% for DexYCB (Fig. 5g).

For the size–speed illusion, the reconstructed joint coefficient ($k_{joint} = -0.1305$) predicted a stronger perceptual effect than the observed relationship (−0.1087). Across 259 psychometric conditions, the model achieved an RMSE of .0755, compared with .0762 for DexYCB Patchwork and .0978 for speed-only. However, the similar aggregate prediction errors concealed a difference in effect magnitude: HOI4D overpredicted the observed size–speed effect by 20.1%, whereas DexYCB underpredicted it by 19.0% (Fig. 5g). Thus, ecological relationships reconstructed from independent interaction datasets predicted the same direction of the size-dependent distortion but differed in magnitude.

We next carried the reconstructed mass–speed relationship into the collision experiments. For collision-speed perception, the image-derived coefficient predicted a 4.77 cm $s^{-1}$ increase in perceived target speed between the smallest and largest motor objects, compared with 4.38 cm $s^{-1}$ observed and 4.75 cm $s^{-1}$ predicted from DexYCB. The model reproduced the volume-dependent distortion with an RMSE of .721 cm $s^{-1}$, compared with 2.023 cm $s^{-1}$ for speed-only.

HOI4D overpredicted the observed effect by 8.9%, closely matching the 8.4% overprediction from DexYCB (Fig. 5g).

Finally, the same coefficient was used to transform target velocity in the relative-mass experiment, retaining the minimal logistic decision readout introduced above. Across the four physical mass-ratio conditions, the observed increase in motor-heavier judgments between the smallest and largest apparent motor objects was 10.12 percentage points. Leave-one-participant-out predictions yielded an increase of 4.20 percentage points from HOI4D, closely matching the 4.18 percentage points predicted from DexYCB. Both models therefore captured the direction of the volume-dependent bias but substantially underestimated its magnitude (58.5% and 58.7%, respectively; Fig. 5g). Mean held-out log loss was likewise nearly identical between HOI4D and DexYCB (.439455 versus .439469).

## Supplementary Methods

### Supplementary Method 1 | Neighborhood selection, gradients and ecological uncertainty

Before estimating the relationships between physical properties and speed, we established the appropriate neighborhood size using ecological prediction accuracy. We evaluated neighborhoods of 25, 50, 75, 100, 150, 200, 300, and 400 episodes using leave-one-object-out validation. For each of the 20 objects, we removed all its recorded interactions, reconstructed the expected-speed field from the remaining objects, and compared the predicted speed at the held-out object's mass–volume coordinates with its observed mean speed. Prediction accuracy, measured by root-mean-squared log-speed error with equal weight given to each object, reached a plateau between 100 and 150 neighboring episodes. We therefore selected an intermediate neighborhood size of 125 episodes, independently of the subsequent mass–speed and volume–speed relationships and their behavioral predictions.

We evaluated these local elasticities numerically on a $50 \times 50$ grid spanning the observed mass–volume ranges. Local elasticities were estimated using centered finite differences with a multiplicative step of $\delta = 1.02$. At each location, we evaluated the change in log expected speed between $m/\sqrt{\delta}$ and $m\sqrt{\delta}$, holding volume constant, and repeated the procedure for volume while holding mass constant. To avoid extrapolation, we retained only locations where the points used to calculate both derivatives fell within the boundaries of the observed mass–volume distribution. The primary ecological coefficients were calculated by averaging the local elasticities across these supported grid locations. Thus, the underlying representation retained locally varying relationships, while the resulting coefficients summarized those relationships for predicting the behavioral effects.

Uncertainty in the ecological coefficients was estimated using 1,000 actor-block bootstrap resamples, preserving the interactions belonging to each sampled actor. Leave-one-actor-out and neighborhood-size sensitivity analyses further assessed the reproducibility of the recovered relationships.

## Supplementary Method 2 | Behavioral prediction scoring and calibration

Model predictions were compared with observed response proportions using summed squared error and root-mean-squared error across the 49 mass–speed and 259 size–speed psychometric conditions. We additionally evaluated trial-level Bernoulli log likelihood on unequal-mass or unequal-size trials, summing likelihoods within participants and testing paired model differences using two-sided t-tests and 95% confidence intervals. For the new size–speed experiment, uncertainty in the observed behavioral effect was estimated by participant resampling, repeating the psychometric fitting procedure in each bootstrap sample.

Observed shifts were the probe setting minus displayed target speed. Predictions were scored over the six conditions; we also mean-centered observed and predicted shifts within each displayed target-speed level to characterize the apparent-volume pattern by correlation and RMSE. Participant-level contrasts and calibration slopes were calculated from condition means, with uncertainty evaluated across participants.

To assess whether the observed volume-dependent pattern matched the magnitude predicted by PW, we calculated a scaling factor for each participant. After subtracting the mean perceptual shift across the three volume ratios separately at each displayed target speed, we regressed each participant's six residual shifts onto the corresponding fixed model predictions, with the intercept constrained to zero. The resulting slope, $\beta$, quantified the observed effect relative to the predicted pattern: $\beta = 0$ indicated no effect in the predicted direction, whereas $\beta = 1$ indicated agreement with the predicted magnitude. We averaged these slopes across the 14 participants and used two-sided one-sample t-tests against zero and one, together with 95% confidence intervals. This analysis evaluated the calibration of the independently generated predictions; $\beta$ was not used to adjust the ecological coefficients or model predictions.

Predictive performance was evaluated by leave-one-participant-out cross-validation: for each held-out participant, the logistic readout was fitted to the other six participants and scored on the held-out judgments. Participant-mean Bernoulli log loss and Brier score were the primary predictive metrics, with paired participant tests and bootstrap confidence intervals. Separately, we compared the observed and fitted 12-condition patterns after centering across apparent-volume levels within each physical mass ratio. The figure’s condition curves used full-sample logistic fits; participant-level projection slopes quantified pattern amplitude but were not used to generate the predictions.

We applied the same participant-level scaling analysis used for collision-speed judgments to the relative-mass experiment. Observed and predicted response probabilities were centered across apparent-volume conditions within each physical mass ratio, and each participant's observed pattern was compared with their leave-one-participant-out predictions. Scaling factors were then tested against zero and one across participants, without modifying the fixed ecological coefficients or behavioral predictions.

## Supplementary Method 3 | External reference database for mass validation

To evaluate mass reconstruction, we constructed an external reference database from the UC San Diego Amazon Reviews 2023 product metadata collection. We processed approximately 7.53 million commercial listings across Home & Kitchen, Tools & Home Improvement, Office Products, and Electronics. Searches using product titles and category-specific keywords identified 620,527 initial candidates. Successive rule-based filters excluded accessories, replacement parts, multipacks, and products inconsistent with the intended object identities. Manual inspection of sampled listings informed more restrictive classification criteria, yielding a filtered reference pool of 62,579 candidate products.

For each analyzed HOI4D object, we searched this reference pool for commercially available products of the corresponding category and subtype, using approximate physical dimensions obtained from SAM3D oriented bounding boxes to identify size-compatible matches. Reported product weights provided external reference estimates against which reconstructed mass could be evaluated. Because these products were not necessarily identical to the recorded objects, and commercial listings sometimes report shipping weights or packaging dimensions, the reference values were treated as approximate benchmarks of physical plausibility rather than direct measurements of the objects themselves.

Geometric and mass comparisons were conducted at the physical-object level rather than the interaction level, preventing repeated encounters with the same object from inflating the validation sample. We evaluated correspondence using correlations between log-transformed estimates and references, including within-category comparisons that removed category-level differences. Absolute discrepancies were also summarized using percentage and ratio-based errors.

## Supplementary Method 4 | HOI4D kinematics and bootstrap uncertainty

To assess the correspondence between hand and object motion, we independently reconstructed object trajectories from HOI4D's annotated three-dimensional object poses. Because these annotations were expressed relative to the moving egocentric camera, we transformed object positions into world coordinates by inverting the frame-specific camera rotation and translation matrices provided by HOI4D. Translational object speeds were then calculated over the same annotated carrying intervals and compared with the world-coordinate hand speeds recovered by HaWoR. Three-frame smoothed carrying speeds were retained for the primary PW analysis, while unsmoothed and five-frame smoothed estimates were evaluated separately to assess sensitivity to the velocity-estimation procedure.

The resulting PW coefficients were calculated by averaging the local elasticities across supported locations, as in the DexYCB analysis. Because the manifold was reconstructed from the HOI4D observations themselves, its geometry and resulting ecological coefficients were determined independently of the DexYCB dataset. Uncertainty was assessed using 1,000 physical-object-block bootstrap samples, preserving all carrying cycles belonging to each sampled object and accounting for changes in supported query locations across resamples.